\documentclass[11pt,a4paper]{article}

\usepackage[margin=2.7cm]{geometry}
\usepackage[utf8]{inputenc}
\usepackage[T1]{fontenc}
\usepackage{tgpagella}
\usepackage{tgcursor}
\usepackage{amsmath}
\usepackage{graphicx}
\usepackage{tikz}
\usetikzlibrary{arrows.meta, positioning, shapes.geometric, calc}
\usepackage{booktabs}
\usepackage{longtable}
\usepackage{array}
\usepackage{xcolor}
\usepackage{enumitem}
\usepackage{listings}
\usepackage{caption}
\usepackage{microtype}
\usepackage{placeins}
\usepackage[colorlinks=true, linkcolor=myblue, citecolor=myblue, urlcolor=myblue]{hyperref}
\usepackage{authblk}

\definecolor{myblue}{HTML}{1F3864}
\definecolor{lightblue}{HTML}{DCE6F1}
\definecolor{accent}{HTML}{C55A11}
\definecolor{codebg}{HTML}{F2F2F2}

\tikzset{
  block/.style={rectangle, draw=myblue, thick, fill=lightblue, rounded corners=3pt,
                text width=2.7cm, align=center, minimum height=1.05cm, font=\small},
  bigblock/.style={rectangle, draw=myblue, thick, fill=lightblue, rounded corners=3pt,
                text width=3.4cm, align=center, minimum height=1.1cm, font=\small},
  jsonbox/.style={rectangle, draw=myblue!70!black, thick, fill=codebg, rounded corners=3pt,
                   align=left, font=\ttfamily\scriptsize, text width=6.6cm, inner sep=6pt},
  lbl/.style={font=\bfseries\small, text=myblue, align=left},
  startstop/.style={rectangle, draw=myblue!80!black, very thick, fill=myblue!25,
                rounded corners=6pt, text width=3.0cm, align=center,
                minimum height=1.1cm, font=\small\bfseries},
  decision/.style={diamond, draw=accent, thick, fill=accent!10, aspect=2.2,
                text width=2.3cm, align=center, font=\scriptsize, inner sep=1pt},
  flowarrow/.style={-{Latex[length=2.8mm, width=2mm]}, thick, myblue!70!black},
  looparrow/.style={-{Latex[length=2.8mm, width=2mm]}, thick, accent, dashed},
}

\title{\textbf{AI-Powered Text-to-SQL System for Large Databases}}
\author{Mukesh Kumar Singh}
\date{}

\begin{document}
\begin{center}
{\LARGE\bfseries AI-Powered Text-to-SQL System for Large Databases}

\vspace{8pt}
{\large\bfseries Mukesh Kumar Singh}

\vspace{4pt}
{Indian Institute of Technology Madras, India}

\vspace{1pt}
{Indian Institute of Technology Jodhpur, India}

\vspace{1pt}
{Personal email: \href{mailto:mukeshonlines@gmail.com}{mukeshonlines@gmail.com}}

\end{center}

\begin{abstract}
\noindent
Enterprise Resource Planning (ERP) databases are large, highly interconnected, and encoded with domain-specific terminology, making them challenging for conventional Text-to-SQL approaches. This paper presents an end-to-end AI-powered Text-to-SQL system for a real enterprise ERP application spanning 68 tables and 1,078 columns across two functional modules. The system comprises four phases: (1) ingestion of ERP design documents into an SME-reviewed schema and business-vocabulary store; (2) hybrid retrieval combining BM25 and a dense embedding model (BAAI/bge-m3) through Reciprocal Rank Fusion (RRF); (3) runtime inference covering module detection, ambiguity resolution, structured intent generation, deterministic SQL compilation, and validation; and (4) local Small Language Model (SLM) training using Qwen2.5-3B-Instruct with LoRA supervised fine-tuning followed by RLVR using Group Relative Policy Optimization (GRPO). Deterministic SQL compilation enforces critical, non-derivable business rules such as a default revision-sequence filter. On a 50-question held-out evaluation set, the trained SLM achieved 92\% table-selection accuracy and 98\% rule-compliance, matching the key production metrics of a hosted frontier-LLM baseline across two independent RLVR runs. RLVR increased training reward from approximately 1.27 after SFT to above 2.2, at a total training cost of approximately USD 1--2 using free-tier GPU credits. The results demonstrate that schema grounding, hybrid retrieval, deterministic SQL generation, and verifiable reinforcement learning can enable a small, locally deployable model to provide an accurate and cost-effective alternative to hosted LLMs for well-scoped enterprise Text-to-SQL tasks, while keeping proprietary schema and query data entirely within the deploying organization's own environment.

\vspace{6pt}
\end{abstract}

\tableofcontents

\section{Introduction}
\label{sec:intro}

Operations users in enterprise settings routinely need answers from large relational ERP databases, but writing correct SQL against such schemas requires knowledge that only a small group of trained engineers possess: which of dozens of similarly named tables to join, which column encodes an active versus a cancelled record, and which silent business rules must be applied regardless of what was explicitly asked in the question. Text-to-SQL research has made substantial progress on the general problem of translating natural language into SQL, but almost entirely on benchmark schemas that are small, human-readable, and free of the structural and semantic traps found in real enterprise systems.

This paper targets that gap directly, using a real enterprise ERP application as the target domain, spanning two functional modules for a combined 68 tables and 1,078 columns -- considerably larger and denser than any single database in the widely used Spider benchmark (Section~\ref{sec:spider}). To avoid disclosing any proprietary information about the source organization, all table names, column names, and example values in this paper have been replaced with generic placeholders; only structural facts needed to support the paper's claims (table/column counts, foreign-key counts, training metrics) are reported.

\subsection{Objective}
\label{sec:objective}

The objective of this work is to design and build a system that takes a plain-English question from an operations user and returns a correct, parameterized SQL query against the ERP database -- grounded in a real operational domain rather than a synthetic or academic one. For example:

User asks:

\begin{quote}\itshape ``Show me the current resource name for ORDER XYZ1234567''\end{quote}
System returns:

\begin{lstlisting}
SELECT RESOURCE.RES_NAME
FROM ORDER_HDR
INNER JOIN RESOURCE ON ORDER_HDR.RES_CURR = RESOURCE.RES_CODE
WHERE ORDER_HDR.REV_SEQ = 0
  AND ORDER_HDR.ORDER_NO = :order_no

params: {"order_no": "XYZ1234567"}
\end{lstlisting}

Two properties of this output are central to the project's design goals. First, the SQL is parameterized -- the literal value never enters the query string, closing off SQL-injection risk. Second, the system silently enforces a domain rule (\texttt{REV\_SEQ = 0}, meaning ``use the live record, not a historical amendment snapshot'') that was not stated in the question but is mandatory for correctness. A second, related objective is to evaluate whether a locally deployed small language model (SLM) can achieve comparable Text-to-SQL performance to a hosted large language model, while keeping proprietary ERP schema and query data entirely within the deploying organization's own environment.

\subsection{Scope}
\label{sec:scope}

This paper covers the design, implementation, and evaluation of a four-phase Text-to-SQL pipeline: (1) automated ingestion of raw ERP table-design documents into a curated, SME-reviewed schema and vocabulary store; (2) hybrid retrieval over that vocabulary; (3) a runtime inference pipeline that compiles validated, parameterized SQL; and (4) an offline SLM training loop (LoRA SFT followed by RLVR/GRPO) that replaces the hosted LLM call in Phase 3 with a locally-trained model. The scope is limited to the two modules described above; several master-data tables referenced by, but not yet ingested into, the schema are identified as future work (Section~\ref{sec:future}).

The remainder of this paper is organized as follows. Section~\ref{sec:problem} identifies the problem and surveys existing Text-to-SQL approaches. Section~\ref{sec:design} describes the system architecture and the methodology of all four phases. Section~\ref{sec:results} presents the experimental results, worked examples, and a comparative analysis against the Spider benchmark. Section~\ref{sec:summary} summarizes the findings, states the limitations of the current work, and recommends directions for future work.

\section{Problem Identification and Definition}
\label{sec:problem}

\subsection{Background}
\label{sec:background}

Text-to-SQL research has progressed through four broad waves, each addressing a limitation of the one before it:

\begin{enumerate}[leftmargin=1.6em, itemsep=4pt, topsep=4pt]
\item Early neural sequence-to-sequence models (Seq2SQL, SQLNet) demonstrated that a learned mapping from natural language to SQL was feasible, but only on WikiSQL-style single-table queries with no joins or nested logic.
\item Schema-aware, cross-domain models, introduced alongside the Spider benchmark for complex, multi-table, cross-domain SQL, explicitly encoded database schema and foreign-key structure. SyntaxSQLNet, IRNet, and RAT-SQL improved on this via schema linking and structural reasoning, but still degraded on schemas larger than benchmark scale.
\item LLM-based prompting and few-shot learning achieved near-human execution accuracy on Spider, but this result assumes the entire schema fits in the prompt -- an assumption that breaks down for enterprise databases with hundreds of tables.
\item Retrieval-Augmented Generation (RAG) addressed that context-size ceiling by indexing schema metadata as embeddings and retrieving only the relevant tables/columns per query, with orchestration frameworks coordinating retrieval, generation, and validation as separate stages. This represents the current state of the art for scaling beyond academic-sized schemas.
\end{enumerate}

Despite this progression, four gaps remain where existing approaches still fall short in an enterprise setting:

\begin{itemize}[leftmargin=1.4em, itemsep=4pt, topsep=4pt]
\item \textbf{Scalability} -- performance degrades sharply as schema size and ambiguity grow beyond benchmark scale.
\item \textbf{High computational cost} -- large prompts and multiple inference calls limit enterprise-scale economics.
\item \textbf{Join-path ambiguity} -- models frequently fail to resolve correct joins when foreign-key constraints are implicit or missing.
\item \textbf{Schema grounding / hallucination} -- insufficient grounding lets LLMs reference non-existent tables or columns.
\end{itemize}

\subsection{Problem Definition and Approach}
\label{sec:problemdef}

The problem statement addressed by this paper is:

\begin{quote}\itshape
``Design and implement an AI-powered Text-to-SQL system that accurately translates natural language into executable SQL for large-scale relational databases with complex schemas, addressing: schema size, model context limitations, correctness of generated queries, and enterprise governance requirements.''
\end{quote}

The approach taken (detailed fully in Section~\ref{sec:design}) is to separate the problem into a one-time, human-verified knowledge-curation stage (Phase 1) that produces a trusted vocabulary of business terms, tables, and rules; a retrieval stage (Phase 2) that keeps the amount of schema context shown to any single model call small and relevant regardless of total schema size; a deterministic compilation and validation stage (Phase 3) that removes correctness and governance risk from the language model's output by never letting the model write raw SQL directly; and an offline training loop (Phase 4) that replaces the costly, externally-hosted LLM call with a small model trained specifically for this task, addressing the computational-cost and data-governance gaps identified above.

\section{System Design and Implementation}
\label{sec:design}

\subsection{System Architecture Overview}
\label{sec:arch}

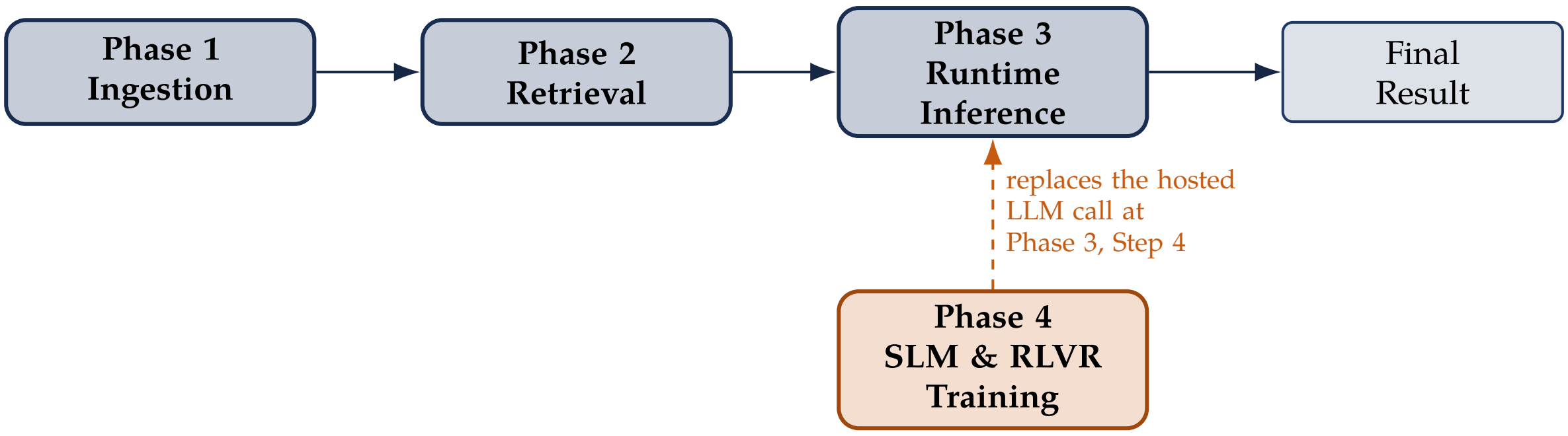
\begin{figure}[htbp]
\centering
\resizebox{\ifdim\width>\linewidth\linewidth\else\width\fi}{!}{%
\begin{tikzpicture}[node distance=1.3cm and 1.1cm]
  \node[startstop] (p1) {Phase 1\\Ingestion};
  \node[startstop, right=of p1] (p2) {Phase 2\\Retrieval};
  \node[startstop, right=of p2] (p3) {Phase 3\\Runtime Inference};
  \node[block, right=1.4cm of p3, fill=myblue!15] (res) {Final\\Result};

  \node[startstop, below=1.6cm of p3, fill=accent!20, draw=accent!80!black] (p4)
        {Phase 4\\SLM \& RLVR Training};

  \draw[flowarrow] (p1) -- (p2);
  \draw[flowarrow] (p2) -- (p3);
  \draw[flowarrow] (p3) -- (res);

  \draw[looparrow] (p4.north) -- (p3.south)
        node[midway, right, align=left, font=\scriptsize, text width=3.3cm]
        {replaces the hosted\\LLM call at\\Phase 3, Step 4};

\end{tikzpicture}%
}
\caption{Overall system architecture: Phases 1--3 are the linear runtime path; Phase 4 is an offline
loop that trains a substitute for the LLM call in Phase 3.}
\label{fig:arch}
\end{figure}

The system is organized as four phases. Phases 1 $\to$ 2 $\to$ 3 form the linear runtime path that every user question takes at inference time. Phase 4 is a separate, offline training loop that produces an alternative engine for one step of that path (step 4 in Phase 3) -- it replaces the hosted LLM call with a small, locally-trained model, and loops back into Phase 3 rather than extending it linearly. Figure~\ref{fig:arch} shows this overall relationship, and Table~\ref{tab:phases} summarizes the role of each phase.

\begin{longtable}{>{\raggedright\arraybackslash}p{0.08\linewidth} >{\raggedright\arraybackslash}p{0.22\linewidth} >{\raggedright\arraybackslash}p{0.6\linewidth}}
\caption{Role of each phase in the overall system.}\label{tab:phases} \\
\toprule
\textbf{Phase} & \textbf{Name} & \textbf{Role} \\
\midrule
\endfirsthead
\toprule
\textbf{Phase} & \textbf{Name} & \textbf{Role} \\
\midrule
\endhead
\endfoot
\bottomrule
\endlastfoot
1 & Ingestion & Converts raw ERP documentation into a structured, SME-verified schema and business-vocabulary store (the single source of truth). \\
\addlinespace[2pt]
2 & Retrieval & Given a question, returns the top-5 most relevant vocabulary entries via hybrid keyword + semantic search. \\
\addlinespace[2pt]
3 & Runtime Inference & Full pipeline: module detection, retrieval, ambiguity resolution, LLM/SLM call, deterministic SQL compilation, validation. \\
\addlinespace[2pt]
4 & SLM \& RLVR Training & Offline loop that trains a small local model to replace the hosted LLM call in Phase 3, step 4. \\
\addlinespace[2pt]
\end{longtable}

\FloatBarrier

\subsection{Phase 1 -- Ingestion}
\label{sec:phase1}

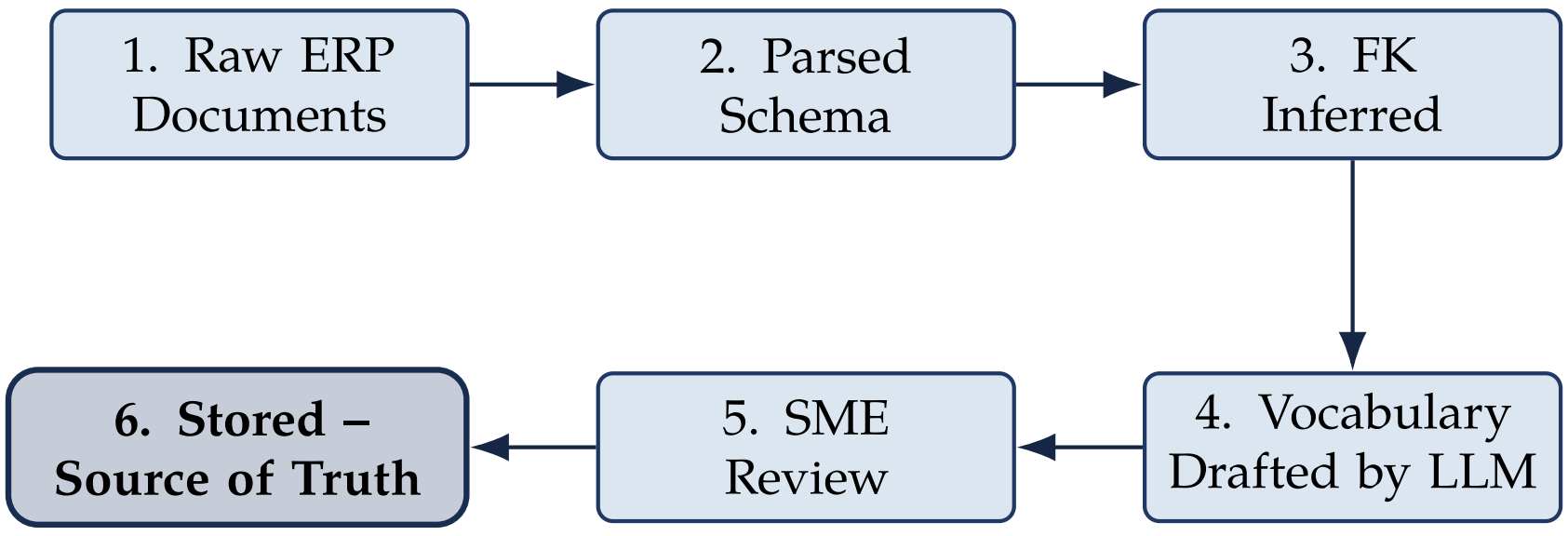
\begin{figure}[htbp]
\centering
\resizebox{\ifdim\width>\linewidth\linewidth\else\width\fi}{!}{%
\begin{tikzpicture}[node distance=0.9cm and 0.9cm]
  \node[block] (s1) {1. Raw ERP\\Documents};
  \node[block, right=of s1] (s2) {2. Parsed\\Schema};
  \node[block, right=of s2] (s3) {3. FK\\Inferred};
  \node[block, below=1.5cm of s3] (s4) {4. Vocabulary\\Drafted by LLM};
  \node[block, left=of s4] (s5) {5. SME\\Review};
  \node[startstop, left=of s5] (s6) {6. Stored --\\Source of Truth};

  \draw[flowarrow] (s1) -- (s2);
  \draw[flowarrow] (s2) -- (s3);
  \draw[flowarrow] (s3) -- (s4);
  \draw[flowarrow] (s4) -- (s5);
  \draw[flowarrow] (s5) -- (s6);
\end{tikzpicture}%
}
\caption{Phase 1 ingestion pipeline: raw documents to a curated, SME-approved schema and vocabulary store.}
\label{fig:phase1}
\end{figure}

Phase 1 converts raw ERP documentation (table-design documents) into structured schema metadata stored in a SQLite database. This is the knowledge foundation every later phase builds on, and is deliberately the only stage where a human-authored document is the input and the only stage requiring SME (subject-matter expert) sign-off. Figure~\ref{fig:phase1} shows the six-step pipeline.

\textbf{Worked example.} A source table-design document contains a table definition for \texttt{ORDER\_PARTY} with rows such as \texttt{ORDER\_ID} (PK), \texttt{REV\_SEQ} (PK), \texttt{PARTY\_TYP} (party-role code), \texttt{PARTY\_CODE}, \texttt{NAME}, plus a remark: ``Reference to order header table''. The pipeline extracts \texttt{ORDER\_PARTY} as a table with composite primary key (\texttt{ORDER\_ID}, \texttt{REV\_SEQ}) and its column list; the FK-inference step reads the remark and proposes \texttt{ORDER\_PARTY.ORDER\_ID} $\to$ \texttt{ORDER\_HDR} as a high-confidence relationship; the LLM then drafts a vocabulary entry (term ``order party name'', aliases ``requester name'', ``recipient name'', ``notify-party name''); a human reviewer confirms an 8-role breakdown matches real operational usage and approves it. The approved entry, schema definition, and relationship all land in the same database record that Phases 2 and 3 read from.

A critical domain rule discovered and handled during ingestion is the \emph{sibling foreign-key bug}: in one of the modules, every order-detail child table shares the identical composite primary key (\texttt{ORDER\_ID}, \texttt{REV\_SEQ}). A naive column-name foreign-key matcher would propose spurious sibling-to-sibling relationships (e.g. an item table's \texttt{ORDER\_ID} pointing to a packaging table) instead of the correct parent-child relationship to the order header table. The fix applied during FK inference is to skip any candidate relationship where the primary-key column set of the two tables is identical.

\subsection{Phase 2 -- Retrieval}
\label{sec:phase2}

\begin{figure}[htbp]
\centering
\resizebox{\ifdim\width>\linewidth\linewidth\else\width\fi}{!}{%
\begin{tikzpicture}[node distance=1.1cm and 1.6cm]
  \node[startstop] (q) {User\\Question};
  \node[block, above right=0.4cm and 1.6cm of q] (bm25) {BM25\\Keyword Search};
  \node[block, below right=0.4cm and 1.6cm of q] (dense) {Dense Search\\(bge-m3)};
  \node[bigblock, right=3.6cm of q, fill=accent!12, draw=accent!80!black]  (rrf) {RRF Fusion\\(k = 60)};
  \node[startstop, right=of rrf] (top5) {Top-5\\Vocabulary\\Entries};

  \draw[flowarrow] (q) -- (bm25);
  \draw[flowarrow] (q) -- (dense);
  \draw[flowarrow] (bm25) -- (rrf);
  \draw[flowarrow] (dense) -- (rrf);
  \draw[flowarrow] (rrf) -- (top5);
\end{tikzpicture}%
}
\caption{Phase 2 hybrid retrieval: keyword (BM25) and semantic (dense) rankings are fused via RRF.}
\label{fig:phase2}
\end{figure}
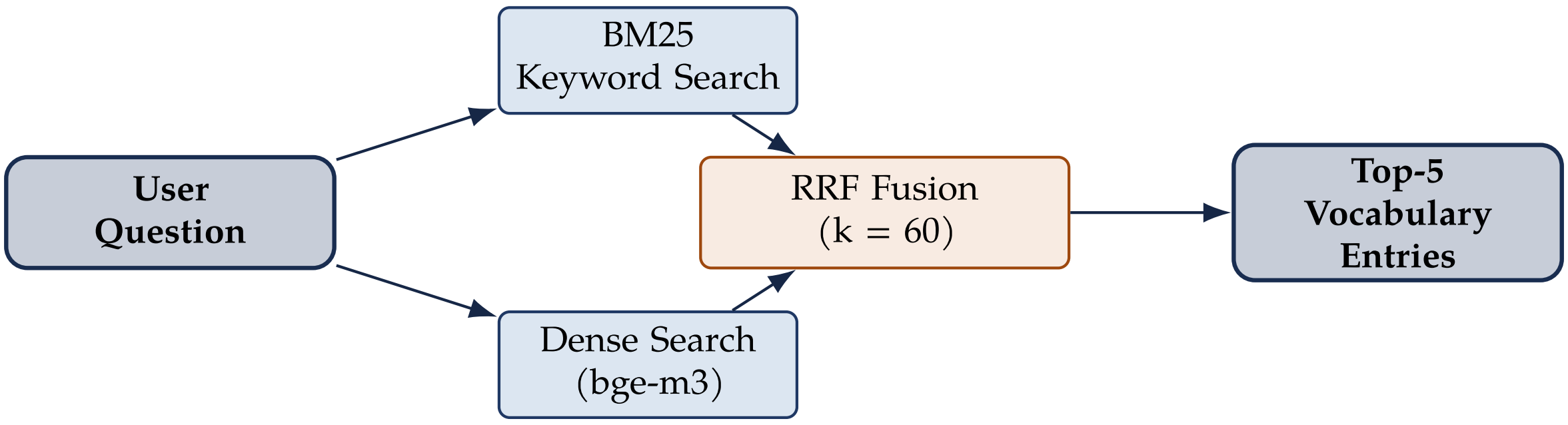

Phase 2 builds a searchable index over the approved vocabulary entries. Given a question, it returns the top-5 most relevant entries using a combination of keyword and semantic search, fused as shown in Figure~\ref{fig:phase2}:

\begin{enumerate}[leftmargin=1.6em, itemsep=4pt, topsep=4pt]
\item BM25 index -- scores each vocabulary entry by how well the query's terms match it.
\item Dense search (BAAI/bge-m3) -- instead of matching literal words, matches meaning via cosine similarity over 768-dimensional embeddings.
\item Reciprocal Rank Fusion (RRF) -- combines both ranked lists: score = sum of $1 / (60 + \text{rank} + 1)$ across each list (see Appendix~\ref{app:rrf} for why $k=60$).
\end{enumerate}

\FloatBarrier

\subsection{Phase 3 -- Runtime Inference}
\label{sec:phase3}

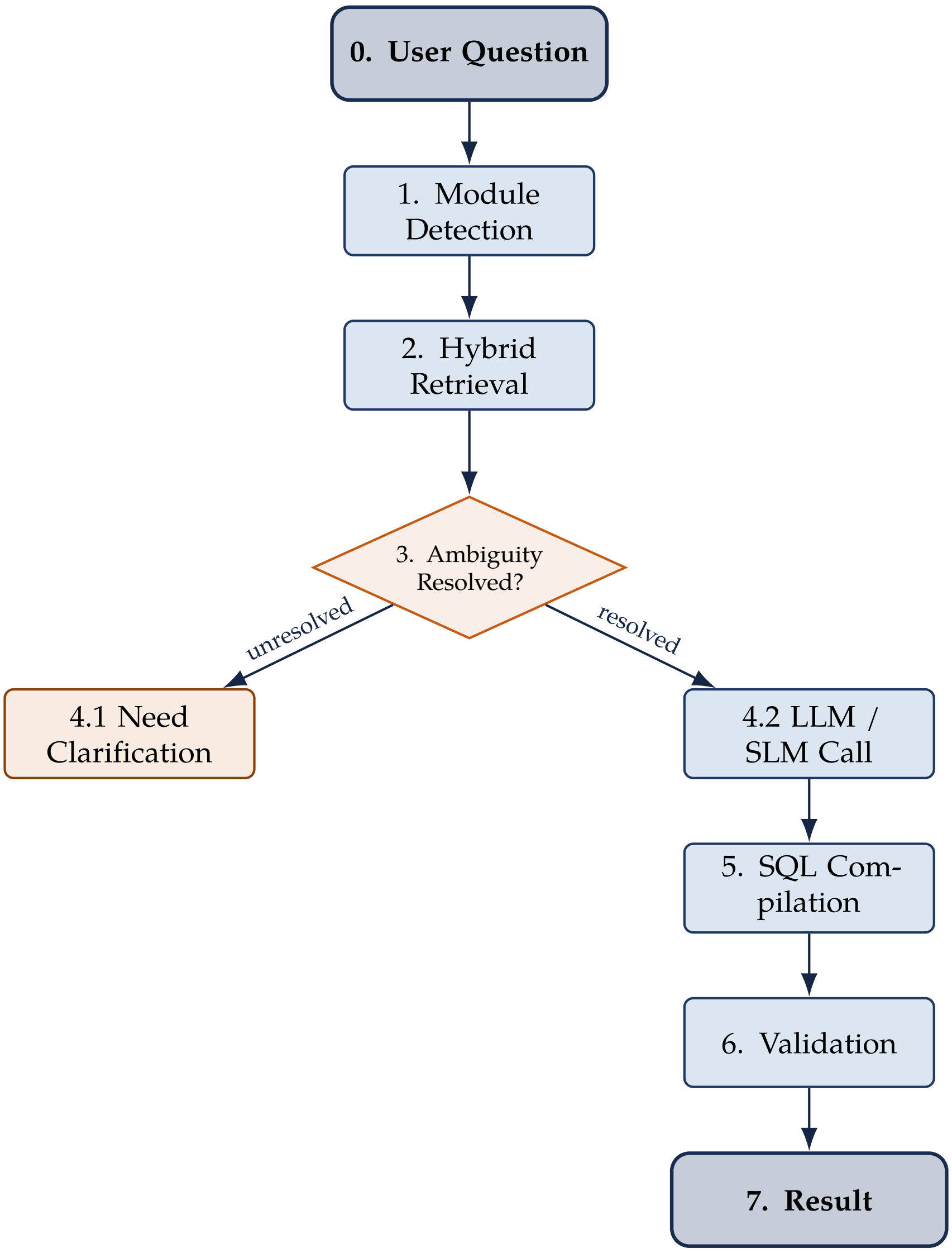
\begin{figure}[htbp]
\centering
\begin{tikzpicture}[node distance=0.75cm and 1.6cm]
  \node[startstop] (q) {0. User Question};
  \node[block, below=of q] (md) {1. Module Detection};
  \node[block, below=of md] (hr) {2. Hybrid Retrieval};
  \node[decision, below=1.0cm of hr] (amb) {3. Ambiguity\\Resolved?};
  \node[block, below left=1.0cm and 1.6cm of amb, fill=accent!12, draw=accent!70!black]
        (clar) {4.1 Need\\Clarification};
  \node[block, below right=1.0cm and 1.6cm of amb] (llm) {4.2 LLM / SLM Call};
  \node[block, below=of llm] (sql) {5. SQL Compilation};
  \node[block, below=of sql] (val) {6. Validation};
  \node[startstop, below=of val] (res) {7. Result};

  \draw[flowarrow] (q) -- (md);
  \draw[flowarrow] (md) -- (hr);
  \draw[flowarrow] (hr) -- (amb);
  \draw[flowarrow] (amb) -- node[above, sloped, font=\scriptsize] {unresolved} (clar);
  \draw[flowarrow] (amb) -- node[above, sloped, font=\scriptsize] {resolved} (llm);
  \draw[flowarrow] (llm) -- (sql);
  \draw[flowarrow] (sql) -- (val);
  \draw[flowarrow] (val) -- (res);
\end{tikzpicture}
\caption{Phase 3 runtime control flow, from raw question to validated, parameterized SQL.}
\label{fig:phase3}
\end{figure}

Phase 3 takes a user question and produces a parameterized SQL query. This is the full end-to-end pipeline used in production, and is the pipeline into which Phase 4's trained SLM is ultimately substituted for the hosted LLM call. Figure~\ref{fig:phase3} shows the full control flow, including the ambiguity branch.

\begin{enumerate}[leftmargin=1.6em, itemsep=4pt, topsep=4pt]
\item Module detection -- determines which of the two modules has the required tables and columns, via keyword-overlap scoring (no LLM call).
\item Hybrid retrieval -- returns the top-5 relevant vocabulary entries (Phase 2).
\item Ambiguity check -- if the top retrieved entry is flagged ambiguous, resolves it automatically toward the default interpretation using override signals and term-keyword overlap.
\item LLM / SLM call -- given the question and the 5 retrieved entries, a prompt is sent to a hosted frontier LLM (or, once trained, the local SLM), which returns a structured JSON intent.
\item SQL compilation -- a deterministic compiler looks up the chosen vocabulary entry and assembles the final SQL, injecting default filters (e.g. \texttt{REV\_SEQ = 0}) as required.
\item Validation -- the finished SQL is checked for correct syntax, valid schema references, and presence of required default filters before being returned to the caller.
\end{enumerate}

A full worked example tracing this exact flow for the question ``current resource name for ORDER XYZ1234567'' is given in Section~\ref{sec:phase3results}.

\FloatBarrier

\subsection{Phase 4 -- SLM and RLVR Training}
\label{sec:phase4}

\begin{figure}[htbp]
\centering
\resizebox{\ifdim\width>\linewidth\linewidth\else\width\fi}{!}{%
\begin{tikzpicture}[node distance=1.0cm and 1.0cm]
  \node[block] (d) {1. Synthetic +\\Golden Examples};
  \node[block, right=of d] (sft) {2. SFT\\(LoRA Imitation)};
  \node[block, right=of sft] (rlvr) {3. RLVR / GRPO\\Refinement};
  \node[startstop, right=of rlvr, fill=accent!20, draw=accent!80!black] (ckpt) {4. Trained\\Checkpoint};
  \node[startstop, below=1.4cm of rlvr] (p3) {Phase 3, Step 4\\LLM / SLM Call};

  \draw[flowarrow] (d) -- (sft);
  \draw[flowarrow] (sft) -- (rlvr);
  \draw[flowarrow] (rlvr) -- (ckpt);
  \draw[looparrow] (ckpt.south) .. controls +(0,-1.2) and +(2.2,0.6) .. (p3.east)
        node[midway, below right, font=\scriptsize, text width=2.6cm, align=center]
        {deploys as a local\\replacement for the\\hosted LLM};
\end{tikzpicture}%
}
\caption{Phase 4 offline training loop: imitation (SFT) followed by reward-driven refinement (RLVR/GRPO),
looping back to replace the hosted LLM call in Phase 3.}
\label{fig:phase4}
\end{figure}
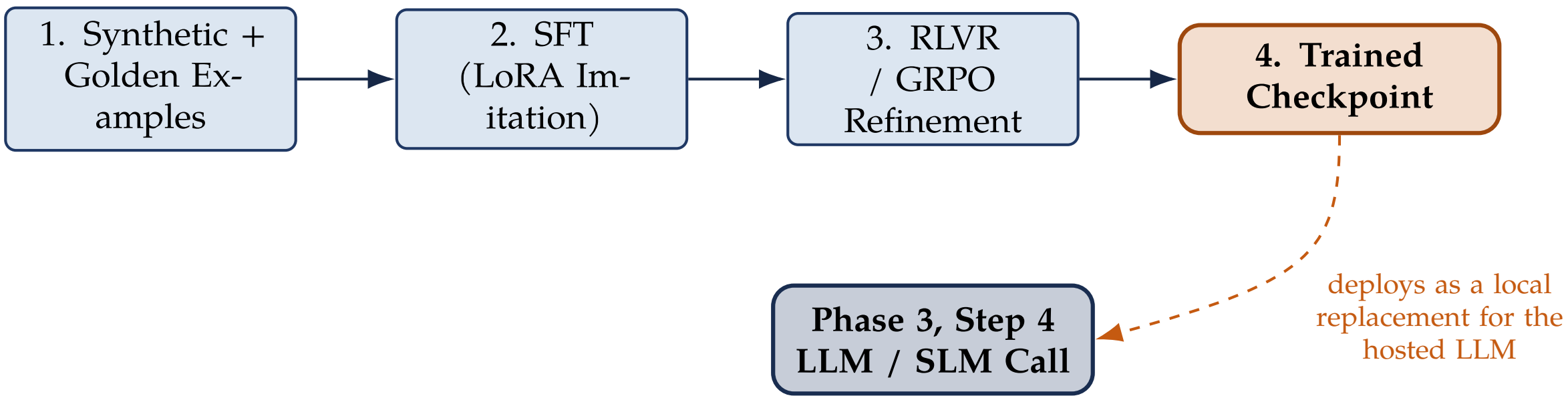

Phase 4 trains a small local model to perform the same structured-intent-generation task the paid hosted LLM was performing in Phase 3, step 4 -- first by imitation on labelled examples, then by reward-driven self-practice -- so that the deployed system no longer depends on an external API call per query. Figure~\ref{fig:phase4} shows the training loop and its relationship to Phase 3.

\begin{enumerate}[leftmargin=1.6em, itemsep=4pt, topsep=4pt]
\item Synthetic + golden training examples -- the 49 approved vocabulary entries, spanning both modules, are expanded into natural-sounding questions, producing a dataset of (question, retrieved context, correct answer) triples: 430 synthetic examples plus 60 hand-verified golden pairs.
\item SFT (imitation learning, LoRA) -- the frozen base model (Qwen2.5-3B-Instruct) with a small trainable LoRA adapter is trained to reproduce the correct structured answer by repeated exposure to the training dataset.
\item RLVR / GRPO (reward-driven refinement) -- starting from the SFT checkpoint, the model attempts the same questions without being shown the correct answer; a graded reward function scores each attempt (using golden reference answers where available for stronger scoring), and Group Relative Policy Optimization updates the model to prefer higher-scoring attempts.
\item Trained checkpoint -- the fully refined LoRA weights are deployable: given any new question and its retrieved context, the checkpoint produces the same kind of structured decision the hosted LLM would have.
\end{enumerate}

\textbf{SFT configuration:}

\begin{longtable}{>{\raggedright\arraybackslash}p{0.3\linewidth} >{\raggedright\arraybackslash}p{0.6\linewidth}}
\caption{LoRA supervised fine-tuning (SFT) configuration.}\label{tab:sft} \\
\toprule
\textbf{Parameter} & \textbf{Value} \\
\midrule
\endfirsthead
\toprule
\textbf{Parameter} & \textbf{Value} \\
\midrule
\endhead
\endfoot
\bottomrule
\endlastfoot
Base model & Qwen/Qwen2.5-3B-Instruct \\
\addlinespace[2pt]
LoRA rank / alpha & r = 16, alpha = 32 \\
\addlinespace[2pt]
LoRA target modules & q\_proj, k\_proj, v\_proj, o\_proj \\
\addlinespace[2pt]
LoRA dropout & 0.05 \\
\addlinespace[2pt]
Epochs & 3 \\
\addlinespace[2pt]
Learning rate & 2e-4, cosine schedule, 20 warm-up steps \\
\addlinespace[2pt]
Batch size & 4 per device x 4 grad-accum = 16 effective \\
\addlinespace[2pt]
Precision & bf16 \\
\addlinespace[2pt]
Max sequence length & 1024 tokens \\
\addlinespace[2pt]
Training data & 347 examples (train split, must have an intent label) \\
\addlinespace[2pt]
Eval data & 83 held-out examples \\
\addlinespace[2pt]
Acceptance gate & >70\% valid, parseable JSON on eval set \\
\addlinespace[2pt]
\end{longtable}

\textbf{RLVR / GRPO configuration:}

\begin{longtable}{>{\raggedright\arraybackslash}p{0.3\linewidth} >{\raggedright\arraybackslash}p{0.6\linewidth}}
\caption{RLVR / GRPO training configuration.}\label{tab:rlvr} \\
\toprule
\textbf{Parameter} & \textbf{Value} \\
\midrule
\endfirsthead
\toprule
\textbf{Parameter} & \textbf{Value} \\
\midrule
\endhead
\endfoot
\bottomrule
\endlastfoot
Starting point & SFT checkpoint (same LoRA adapter, continued) \\
\addlinespace[2pt]
Learning rate & 1e-5 \\
\addlinespace[2pt]
Batch size / grad-accum & 4 / 8 -> 32 effective \\
\addlinespace[2pt]
Completions per prompt & 4 (num\_generations) \\
\addlinespace[2pt]
Max completion length & 128 tokens \\
\addlinespace[2pt]
Sampling temperature & 1.5 (needed so the 4 completions differ enough to learn from) \\
\addlinespace[2pt]
Precision & bf16, flash-attention-2 when available \\
\addlinespace[2pt]
Checkpoint frequency & every 5 steps, last 10 kept \\
\addlinespace[2pt]
Training data & same train split pool (no intent label required this time) \\
\addlinespace[2pt]
Reward reference & 60 hand-verified question/SQL pairs \\
\addlinespace[2pt]
\end{longtable}

\textbf{Reward function -- 5 graded tiers:}

\begin{longtable}{>{\raggedright\arraybackslash}p{0.06\linewidth} >{\raggedright\arraybackslash}p{0.42\linewidth} >{\raggedright\arraybackslash}p{0.18\linewidth} >{\raggedright\arraybackslash}p{0.24\linewidth}}
\caption{RLVR graded reward function tiers.}\label{tab:reward} \\
\toprule
\textbf{Tier} & \textbf{Check} & \textbf{Fail} & \textbf{Pass} \\
\midrule
\endfirsthead
\toprule
\textbf{Tier} & \textbf{Check} & \textbf{Fail} & \textbf{Pass} \\
\midrule
\endhead
\endfoot
\bottomrule
\endlastfoot
1 & SQL parses & -1.0 & +1.0 \\
\addlinespace[2pt]
2 & No hallucinated table/column & -2.0 & +1.0 \\
\addlinespace[2pt]
3 & Required default filters present & -1.0 & +0.5 \\
\addlinespace[2pt]
4 & Selected tables match the golden answer (only if a golden pair matches this exact question) & -0.5 & +1.0 (+0.5 more if columns also overlap >=80\%) \\
\addlinespace[2pt]
5 & Live execution matches the golden result (only if golden result + test DB available) & -0.5 (-1.0 on execution error) & +2.0 \\
\addlinespace[2pt]
\end{longtable}

Maximum score: +3.5 without a golden reference, +5.5 with a full golden pair including verified execution results.

\FloatBarrier

\section{Results and Discussion}
\label{sec:results}

\subsection{Phase 1 Results}
\label{sec:phase1results}

Final ingested state, stored in a single SQLite database:

\begin{longtable}{>{\raggedright\arraybackslash}p{0.4\linewidth} >{\raggedright\arraybackslash}p{0.35\linewidth}}
\caption{Final Phase 1 ingested schema and vocabulary counts.}\label{tab:phase1results} \\
\toprule
\textbf{Table} & \textbf{Current Count} \\
\midrule
\endfirsthead
\toprule
\textbf{Table} & \textbf{Current Count} \\
\midrule
\endhead
\endfoot
\bottomrule
\endlastfoot
schema\_tables & 68 tables \\
\addlinespace[2pt]
schema\_columns & 1,078 columns \\
\addlinespace[2pt]
fk\_relationships (approved) & 69 relationships \\
\addlinespace[2pt]
vocab\_entries (approved) & 49 entries \\
\addlinespace[2pt]
\end{longtable}

\begin{figure}[htbp]
\centering
\resizebox{\linewidth}{!}{%
\begin{tikzpicture}
  \node[lbl] (l1) {schema\_tables};
  \node[jsonbox, below=0.15cm of l1] (b1) {
\{\\
\ \ "table\_name": "ORDER\_PARTY",\\
\ \ "module": "ORDER\_MGMT",\\
\ \ "source\_doc": "table\_design/ORDER\_MGMT.docx",\\
\ \ "ingested\_at": "2026-06-27T07:12:51Z"\\
\}
};

  \node[lbl, below=0.35cm of b1] (l2) {schema\_columns (one of several rows)};
  \node[jsonbox, below=0.15cm of l2] (b2) {
\{\\
\ \ "table\_name": "ORDER\_PARTY",\\
\ \ "col\_name": "ADDR\_1",\\
\ \ "col\_type": "VARCHAR(49)",\\
\ \ "is\_pk": 0,\\
\ \ "description": "Address line 1 of the\\
\ \ \ \ party's address"\\
\}
};

  \node[lbl, below=0.35cm of b2] (l3) {fk\_relationships};
  \node[jsonbox, below=0.15cm of l3] (b3) {
\{\\
\ \ "from\_table": "ORDER\_PARTY", "from\_column": "ORDER\_ID",\\
\ \ "to\_table": "ORDER\_HDR", "to\_column": "ORDER\_ID",\\
\ \ "confidence": "high",\\
\ \ "status": "approved"\\
\}
};

  \coordinate (midleft) at ($(b1.east)!0.5!(b3.east)$);
  \node[jsonbox, right=2.6cm of midleft, anchor=west, text width=7.4cm, minimum height=9.4cm]
        (b4) {
\{\\
\ \ "id": "om\_009",\\
\ \ "term": "order current resource name",\\
\ \ "entry\_type": "multi\_table",\\
\ \ "module": "ORDER\_MGMT",\\
\ \ "aliases": [\\
\ \ \ \ "which resource is the order on",\\
\ \ \ \ "current assigned resource for order",\\
\ \ \ \ "resource assigned to order"\\
\ \ ],\\
\ \ "tables": [\\
\ \ \ \ \{"alias": "ORD", "full\_name": "ORDER\_HDR", "role": "anchor"\},\\
\ \ \ \ \{"alias": "RES", "full\_name": "RESOURCE", "role": "lookup"\}\\
\ \ ],\\
\ \ "columns": [\{"table\_alias": "RES", "col\_name": "RES\_NAME"\}],\\
\ \ "join\_clauses": ["ORD.RES\_CURR = RES.RES\_CODE"],\\
\ \ "filter\_conditions": [],\\
\ \ "default\_apply": false,\\
\ \ "ambiguity\_flag": true,\\
\ \ "ambiguity\_note": "Did you mean the currently\\
\ \ \ \ assigned resource (RES\_CURR) or the originally\\
\ \ \ \ planned resource (RES\_PLANNED)?",\\
\ \ "override\_signals": ["current", "assigned", "RES\_CURR"],\\
\ \ "sample\_questions": ["What resource is ORDER\\
\ \ \ \ XYZ1234567 on?"]\\
\}
};
  \node[lbl, above=0.15cm of b4, text width=7.4cm] (l4) {vocab\_entries -- richest structure, used in Phases 2--4};

  \coordinate (t1) at ($(b4.north west)!0.12!(b4.south west)$);
  \coordinate (t2) at ($(b4.north west)!0.5!(b4.south west)$);
  \coordinate (t3) at ($(b4.north west)!0.88!(b4.south west)$);

  \draw[flowarrow, myblue!60] (b1.east) -- ++(0.9,0) |- (t1);
  \draw[flowarrow, myblue!60] (b2.east) -- ++(0.9,0) |- (t2);
  \draw[flowarrow, myblue!60] (b3.east) -- ++(0.9,0) |- (t3);
\end{tikzpicture}%
}
\caption{Phase 1 final output: schema facts (\texttt{schema\_tables}, \texttt{schema\_columns}, \texttt{fk\_relationships}) feed into the approved \texttt{vocab\_entries} record -- the structure Phases 2--4 read from -- shown here for the worked \texttt{ORDER\_PARTY} / \texttt{om\_009} example carried through this paper.}
\label{fig:phase1results}
\end{figure}
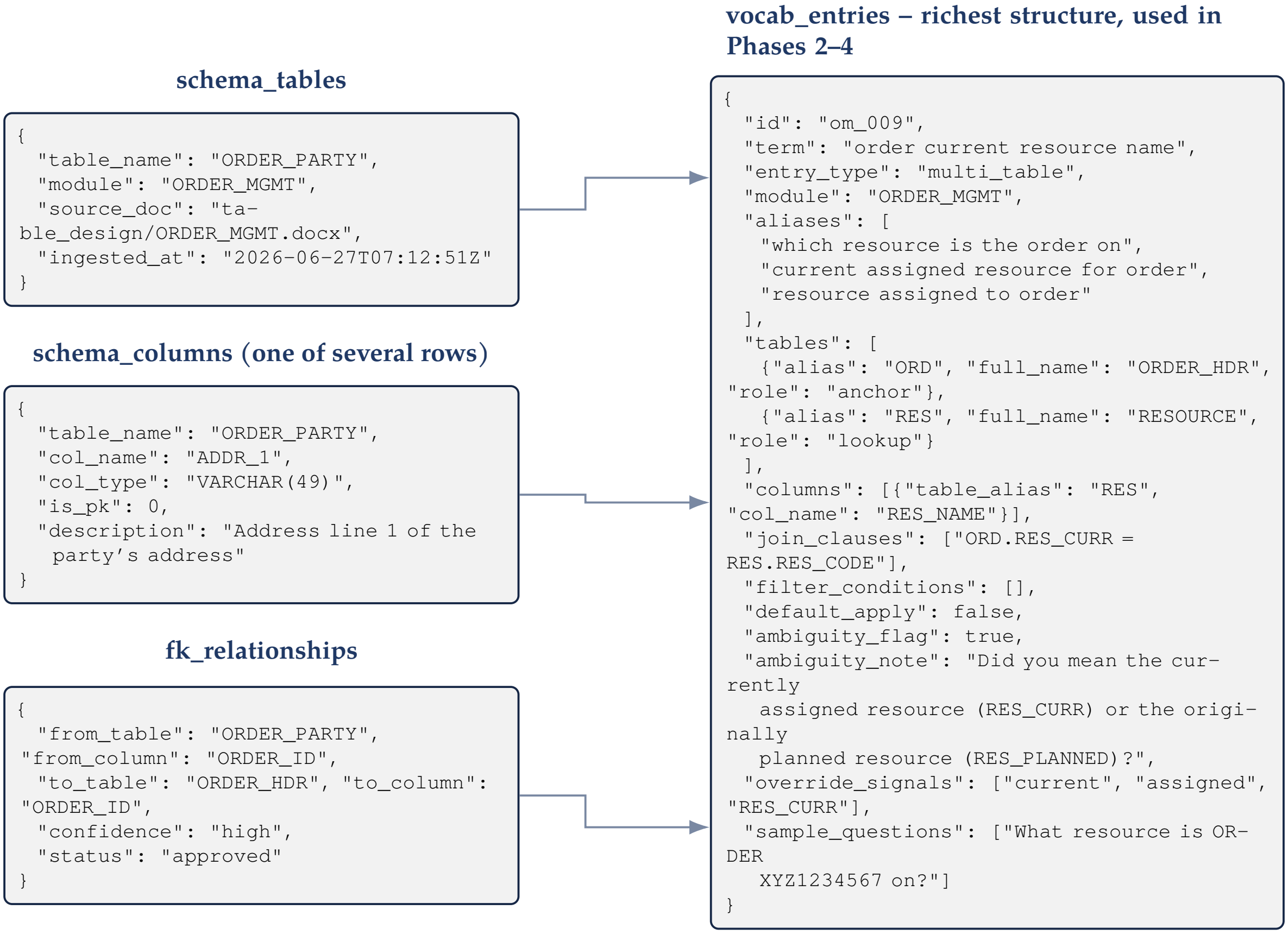

Figure~\ref{fig:phase1results} illustrates how this final SQLite record is structured: three left-hand tables (\texttt{schema\_tables}, \texttt{schema\_columns}, \texttt{fk\_relationships}) capture the raw structural facts about the schema, while \texttt{vocab\_entries} -- the richest of the four -- is the structure actually consumed by Phases 2 through 4.

\FloatBarrier

\subsection{Phase 2 Results -- Worked Example}
\label{sec:phase2results}

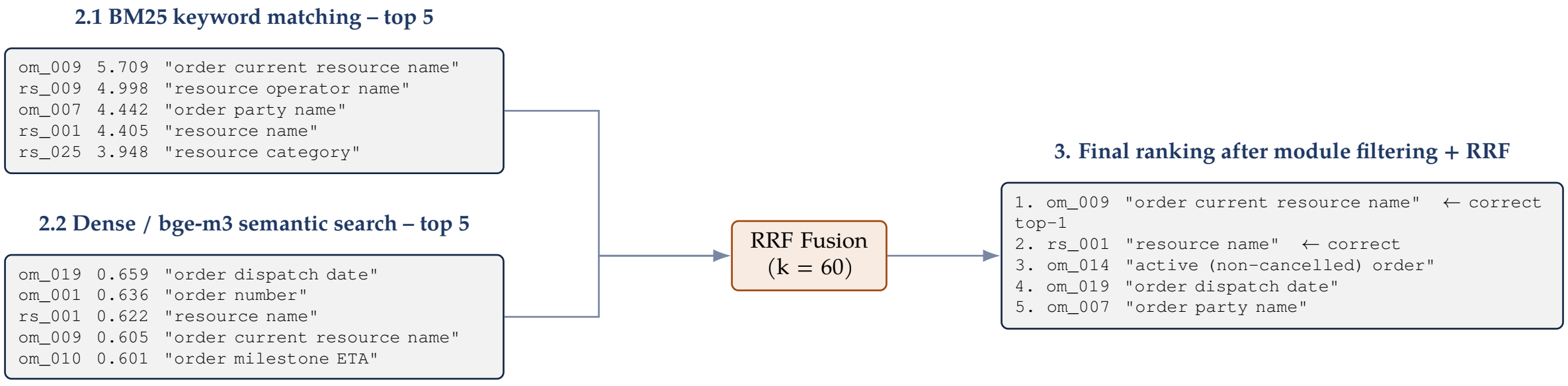
\begin{figure}[htbp]
\centering
\resizebox{\linewidth}{!}{%
\begin{tikzpicture}
  \node[lbl] (l1) {2.1 BM25 keyword matching -- top 5};
  \node[jsonbox, below=0.15cm of l1, text width=7.5cm] (b1) {
om\_009\ \ 5.709\ \ "order current resource name"\\
rs\_009\ \ 4.998\ \ "resource operator name"\\
om\_007\ \ 4.442\ \ "order party name"\\
rs\_001\ \ 4.405\ \ "resource name"\\
rs\_025\ \ 3.948\ \ "resource category"
};

  \node[lbl, below=0.5cm of b1] (l2) {2.2 Dense / bge-m3 semantic search -- top 5};
  \node[jsonbox, below=0.15cm of l2, text width=7.5cm] (b2) {
om\_019\ \ 0.659\ \ "order dispatch date"\\
om\_001\ \ 0.636\ \ "order number"\\
rs\_001\ \ 0.622\ \ "resource name"\\
om\_009\ \ 0.605\ \ "order current resource name"\\
om\_010\ \ 0.601\ \ "order milestone ETA"
};

  \node[bigblock, right=3.6cm of b1, fill=accent!12, draw=accent!80!black,
        text width=2.2cm, yshift=-2.3cm] (rrf) {RRF Fusion\\(k = 60)};

  \node[jsonbox, right=1.8cm of rrf, text width=8.5cm] (b3) {
1. om\_009\ \ "order current resource name" \ \ $\leftarrow$ correct top-1\\
2. rs\_001\ \ "resource name" \ \ $\leftarrow$ correct\\
3. om\_014\ \ "active (non-cancelled) order"\\
4. om\_019\ \ "order dispatch date"\\
5. om\_007\ \ "order party name"
};
  \node[lbl, above=0.15cm of b3] (l3) {3. Final ranking after module filtering + RRF};

  \draw[flowarrow, myblue!60] (b1.east) -- ++(1.5,0) |- (rrf.west);
  \draw[flowarrow, myblue!60] (b2.east) -- ++(1.5,0) |- (rrf.west);
  \draw[flowarrow, myblue!60] (rrf.east) -- (b3.west);
\end{tikzpicture}%
}
\caption{Phase 2 worked example: BM25 and dense rankings disagree on rank 1, but RRF fusion (after module filtering) surfaces the entries both methods agree on, producing the correct final ranking.}
\label{fig:phase2results}
\end{figure}

For the question ``current resource name for ORDER XYZ1234567'', BM25 keyword matching alone ranks \texttt{om\_009} (``order current resource name'') first largely by chance, while dense semantic search alone incorrectly ranks \texttt{om\_019} (``order dispatch date'') first. Neither single method is reliable on its own. After module filtering across both modules and RRF fusion, the entry both methods agree is relevant -- \texttt{om\_009} -- rises to rank 1, followed by \texttt{rs\_001} (``resource name''), confirming that combining both weak signals produces the correct top result even though neither ranker alone found it reliably. Figure~\ref{fig:phase2results} shows the two input rankings and the fused output side by side.

\FloatBarrier

\subsection{Phase 3 Results -- Worked Example}
\label{sec:phase3results}

\begin{figure}[htbp]
\centering
\resizebox{\linewidth}{!}{%
\begin{tikzpicture}[node distance=0.15cm and 1.0cm]
  \node[lbl] (l1) {1. Module detection};
  \node[jsonbox, below=0.15cm of l1, text width=5.6cm, minimum height=3.0cm] (b1) {
ORDER\_MGMT: "resource"+"name"+"order" = 3\\
RESOURCE\_SCHED: "resource"+"name" = 2\\
ratio = 2/3 = 0.67 $<$ 0.80 threshold\\
$\Rightarrow$ only ORDER\_MGMT selected
};

  \node[lbl, right=4.0cm of l1] (l2) {2. Hybrid retrieval (top 5)};
  \node[jsonbox, below=0.15cm of l2, right=3.0cm of b1, text width=5.6cm, minimum height=3.0cm] (b2) {
[om\_009, om\_012, om\_001, om\_011, om\_016]
};

  \node[lbl, right=4.5cm of l2] (l3) {3. Ambiguity check (term-keyword fallback)};
  \node[jsonbox, below=0.15cm of l3, right=3.0cm of b2, text width=5.6cm, minimum height=3.0cm] (b3) {
om\_009.ambiguity\_flag = true\\
override\_signals: no literal match in question\\
term\_words ["resource","name","current"] vs question\\
match count = 2 $\geq$ 2 $\Rightarrow$ RESOLVED (RES\_CURR)
};

  \node[lbl, below=1.0cm of b3] (l4) {4. LLM call -- structured intent returned};
  \node[jsonbox, below=0.15cm of l4, text width=5.6cm, minimum height=3.6cm] (b4) {
\{\\
\ \ "intent": "lookup",\\
\ \ "vocab\_entry\_ids": ["om\_009"],\\
\ \ "filters": \{"ORDER\_HDR.ORDER\_NO": "XYZ1234567"\},\\
\ \ "aggregation": null,\\
\ \ "disambiguation\_choice": null\\
\}
};

  \node[lbl, left=3.3cm of l4] (l5) {5. SQL compilation};
  \node[jsonbox, below=0.15cm of l5, left=3.0cm of b4, text width=5.6cm, minimum height=3.6cm] (b5) {
SELECT RESOURCE.RES\_NAME\\
FROM ORDER\_HDR JOIN RESOURCE ON ORDER\_HDR.RES\_CURR = RESOURCE.RES\_CODE\\
WHERE ORDER\_HDR.REV\_SEQ = 0\\
\ \ AND ORDER\_HDR.ORDER\_NO = :order\_no
};

  \node[lbl, left=6.5cm of l5] (l6) {6. Validation};
  \node[jsonbox, below=0.15cm of l6, left=3.0cm of b5, text width=5.6cm, minimum height=3.6cm,
        fill=accent!10, draw=accent!80!black] (b6) {
FAIL\_SYNTAX? No -- parses correctly\\
FAIL\_SCHEMA? No -- all refs valid\\
FAIL\_DEFAULTS? No -- REV\_SEQ = 0 present\\
Status: OK
};

  \draw[flowarrow, myblue!60] (b1.east) -- (b2.west);
  \draw[flowarrow, myblue!60] (b2.east) -- (b3.west);
  \draw[flowarrow, myblue!60] (b3.south) -- (b4.north);
  \draw[flowarrow, myblue!60] (b4.west) -- (b5.east);
  \draw[flowarrow, myblue!60] (b5.west) -- (b6.east);
\end{tikzpicture}%
}
\caption{Phase 3 worked example: the full six-step pipeline for ``current resource name for ORDER XYZ1234567'', showing the actual intermediate values at each stage -- module scores, retrieved entries, ambiguity resolution, the LLM's structured intent, the compiled SQL, and validation outcome.}
\label{fig:phase3worked}
\end{figure}
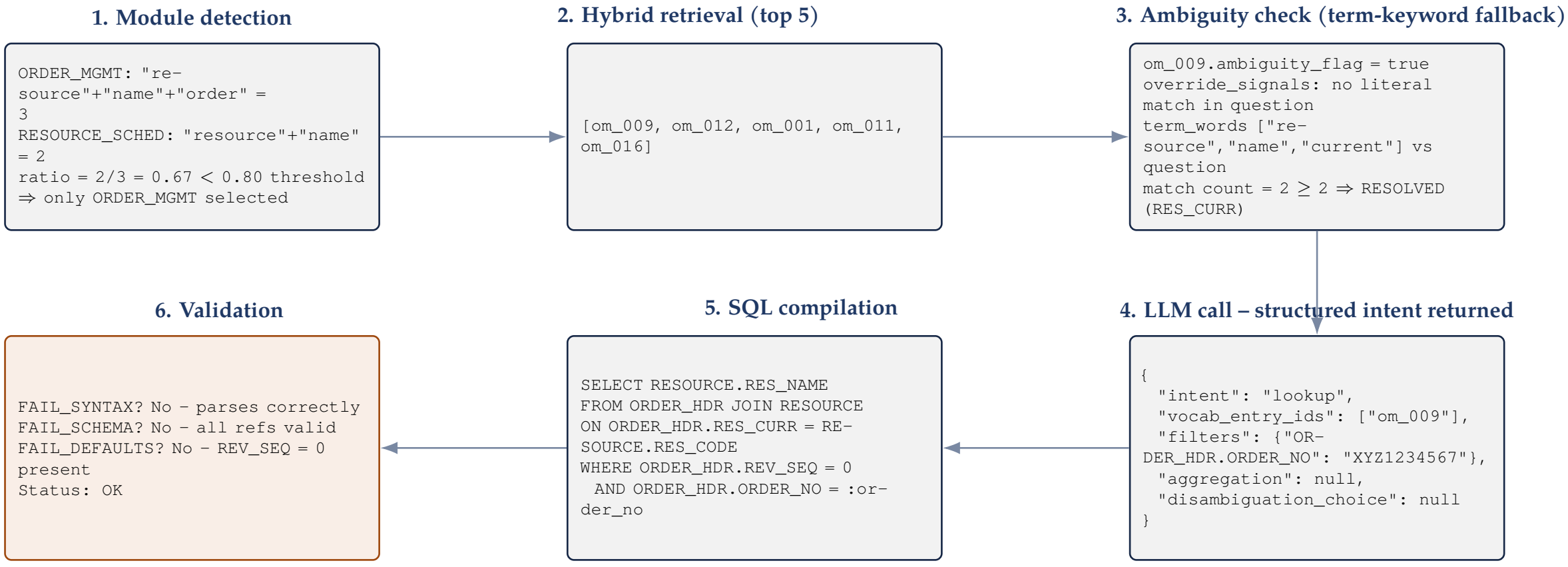

Tracing the same question through the full runtime pipeline (Figure~\ref{fig:phase3}): module detection scores the Order Management module at 3 (``resource''+``name''+``order'') vs. the Resource Scheduling module at 2, and since the ratio (2/3 = 0.67) is below the 0.80 inclusion threshold, only the Order Management module is selected. Retrieval within that module returns [\texttt{om\_009}, \texttt{om\_012}, \texttt{om\_001}, \texttt{om\_011}, \texttt{om\_016}]. The top entry \texttt{om\_009} is flagged ambiguous (current resource \texttt{RES\_CURR} vs. originally planned resource \texttt{RES\_PLANNED}); since none of its override signals appear literally in the question, the term-keyword fallback is used: 2 of \texttt{om\_009}'s significant term words (``resource'', ``name'') appear in the question, meeting the resolution threshold, so the query resolves automatically to the default interpretation (\texttt{RES\_CURR}). The LLM is then given the question plus the 5 retrieved entries and returns:

\begin{lstlisting}
{
  "intent": "lookup",
  "vocab_entry_ids": ["om_009"],
  "filters": {"ORDER_HDR.ORDER_NO": "XYZ1234567"},
  "aggregation": null,
  "disambiguation_choice": null
}
\end{lstlisting}

The compiler deterministically reads \texttt{om\_009}'s tables, columns, and join clause from the vocab store, adds the parameterized filter from the intent, and assembles the final SQL, which passes syntax validation (via a SQL parsing library), schema-reference validation, and default-filter validation (\texttt{REV\_SEQ = 0} present) with status OK. Figure~\ref{fig:phase3worked} traces all six steps for this question end to end, with the actual intermediate values produced at each stage.

\FloatBarrier

\subsection{Phase 4 Results -- SFT and RLVR Training Runs}
\label{sec:phase4results}

\textbf{SFT training results} (Qwen/Qwen2.5-3B-Instruct + LoRA):

\begin{longtable}{>{\raggedright\arraybackslash}p{0.13\linewidth} >{\raggedright\arraybackslash}p{0.1\linewidth} >{\raggedright\arraybackslash}p{0.13\linewidth} >{\raggedright\arraybackslash}p{0.44\linewidth}}
\caption{SFT training progress -- loss and token accuracy per epoch.}\label{tab:sftresults} \\
\toprule
\textbf{Epoch} & \textbf{Loss} & \textbf{Token Acc.} & \textbf{Notes} \\
\midrule
\endfirsthead
\toprule
\textbf{Epoch} & \textbf{Loss} & \textbf{Token Acc.} & \textbf{Notes} \\
\midrule
\endhead
\endfoot
\bottomrule
\endlastfoot
0.48 & 2.282 & 67.8\% & Model starting to learn JSON structure \\
\addlinespace[2pt]
0.95 & 1.461 & 70.7\% & Past the 70\% SFT acceptance threshold \\
\addlinespace[2pt]
1.43 & 0.983 & 78.7\% & -- \\
\addlinespace[2pt]
1.90 & 0.640 & 85.4\% & -- \\
\addlinespace[2pt]
2.38 & 0.490 & 88.5\% & -- \\
\addlinespace[2pt]
2.86 & 0.432 & 89.5\% & -- \\
\addlinespace[2pt]
3.00 (final) & 0.431 & 90.4\% & Runtime: 2.1 hrs on T4 GPU \\
\addlinespace[2pt]
\end{longtable}

Post-training evaluation: valid-JSON fraction on the eval set reached 85/85 = 100.0\%, passing the >70\% acceptance gate.

\textbf{RLVR / GRPO runs:}

\begin{itemize}[leftmargin=1.4em, itemsep=4pt, topsep=4pt]
\item Run 1 -- from the SFT checkpoint; peak training reward \textasciitilde{}1.27 (checkpoint-50).
\item Run 2 -- continued from checkpoint-50, lr 1e-5, saving every 5 steps. Best checkpoint: checkpoint-65, reward 2.222. Training collapsed at step 75 (grad\_norm = 0, entropy < 0.2 -- all generated completions became identical).
\item Run 3 -- continued from checkpoint-65 with 11 additional hand-crafted examples (the reward-reference gap for 4 remaining table-mismatch patterns had not yet been fully closed at the time). Best checkpoint: checkpoint-20, reward 2.200. Training collapsed earlier, at step 25, with no further real learning signal.
\end{itemize}

\begin{figure}[htbp]
\centering
\includegraphics[width=0.90\linewidth]{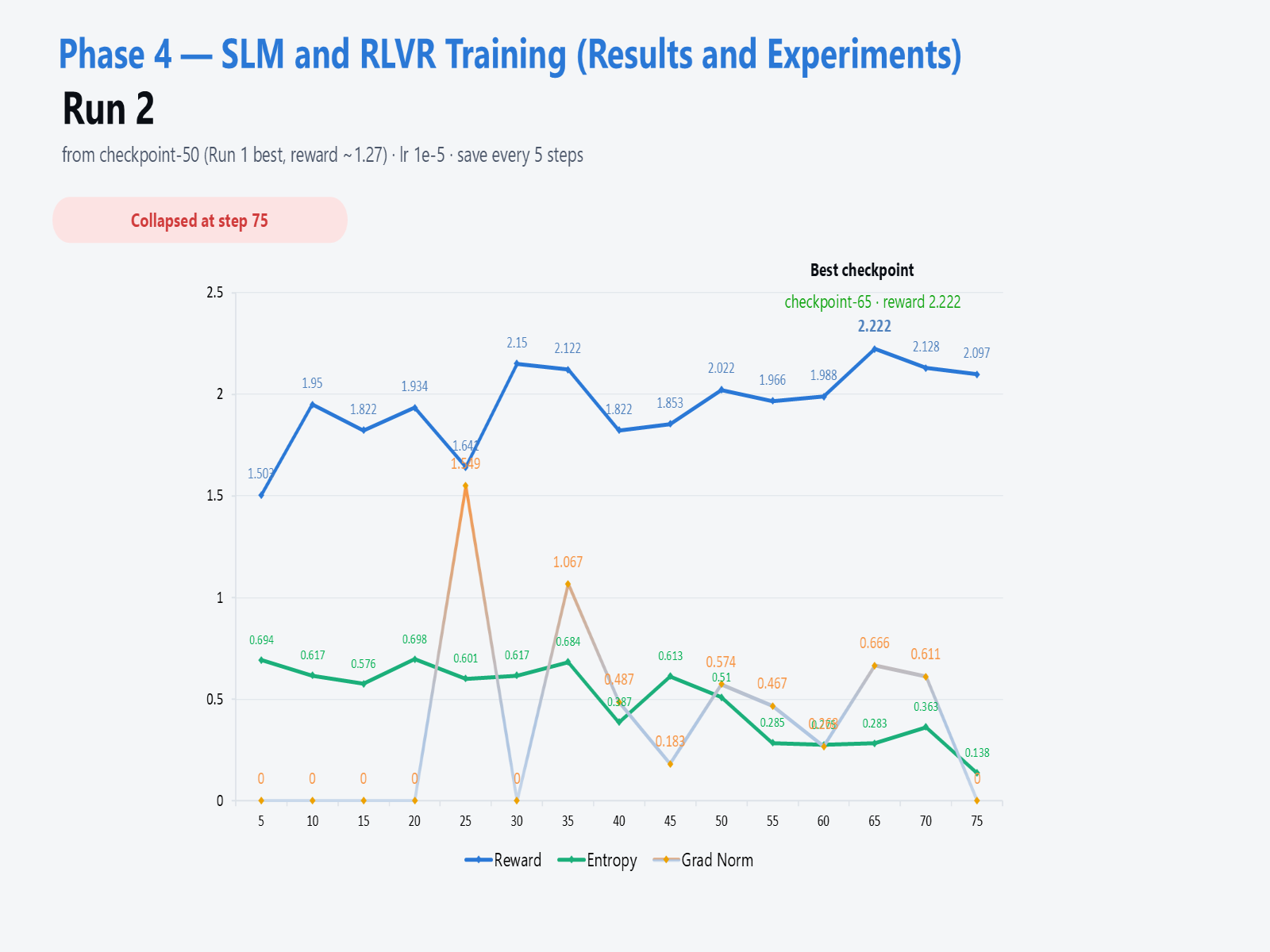}
\caption{Run 2 RLVR/GRPO training dynamics -- reward, entropy, and grad norm per step, ending in collapse at step 75.}
\label{fig:run2chart}

\vspace{8pt}

\includegraphics[width=0.90\linewidth]{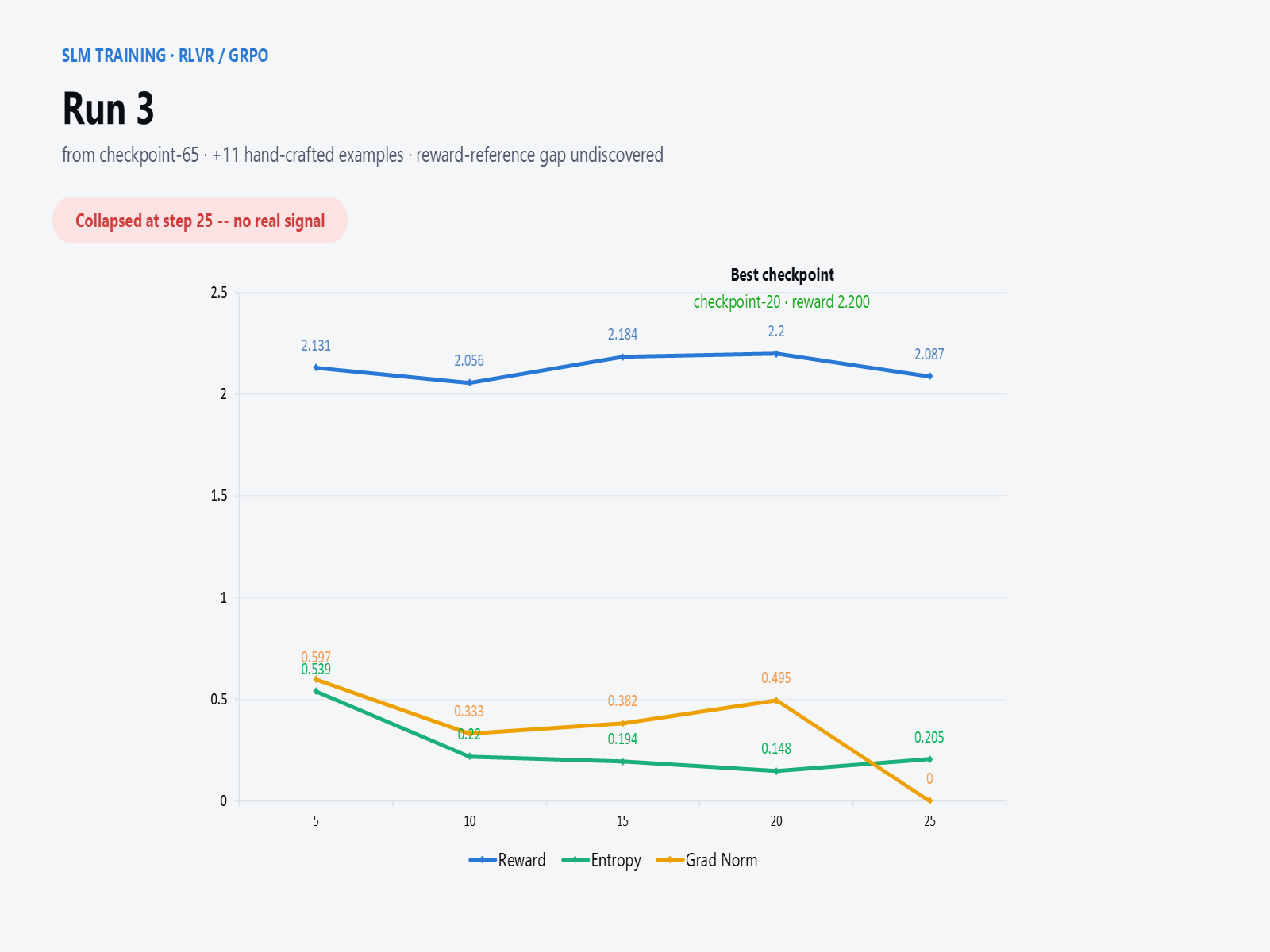}
\caption{Run 3 RLVR/GRPO training dynamics -- reward, entropy, and grad norm per step, ending in collapse at step 25 with no further real learning signal.}
\label{fig:run3chart}
\end{figure}

\FloatBarrier

Comparison against the hosted frontier-LLM baseline on a 50-question held-out evaluation set, across all RLVR runs:

\begin{longtable}{>{\raggedright\arraybackslash}p{0.26\linewidth} >{\raggedright\arraybackslash}p{0.18\linewidth} >{\raggedright\arraybackslash}p{0.09\linewidth} >{\raggedright\arraybackslash}p{0.17\linewidth} >{\raggedright\arraybackslash}p{0.17\linewidth}}
\caption{Final comparison: hosted frontier-LLM baseline vs. locally-trained SLM, across RLVR runs 1--3.}\label{tab:finalcompare} \\
\toprule
\textbf{Metric} & \textbf{Hosted LLM} & \textbf{Run 1} & \textbf{Run 2 (ckpt-65)} & \textbf{Run 3 (ckpt-20)} \\
\midrule
\endfirsthead
\toprule
\textbf{Metric} & \textbf{Hosted LLM} & \textbf{Run 1} & \textbf{Run 2 (ckpt-65)} & \textbf{Run 3 (ckpt-20)} \\
\midrule
\endhead
\endfoot
\bottomrule
\endlastfoot
Eval set size & 50 & -- & 50 & 50 \\
\addlinespace[2pt]
Pipeline returns SQL & 100\% & -- & 100\% & 100\% \\
\addlinespace[2pt]
SQL parses & -- & -- & 100\% & 100\% \\
\addlinespace[2pt]
Schema refs valid & -- & -- & 100\% & 100\% \\
\addlinespace[2pt]
Default filters OK & -- & -- & 96\% & 96\% \\
\addlinespace[2pt]
Revision-filter correct & 98\% & -- & 98\% & 98\% \\
\addlinespace[2pt]
Tables fully match & 92\% & -- & 92\% & 92\% \\
\addlinespace[2pt]
Avg. table overlap & 95\% & -- & 95\% & 95\% \\
\addlinespace[2pt]
Avg. column overlap & -- & -- & 75\% & 73\% \\
\addlinespace[2pt]
Avg. filter overlap & 75\% & -- & 74\% & 72\% \\
\addlinespace[2pt]
Peak training reward & -- & \textasciitilde{}1.27 & 2.222 & 2.200 \\
\addlinespace[2pt]
Collapse point & -- & not tracked & step 75 & step 25 \\
\addlinespace[2pt]
\end{longtable}

Note: for the entire project, a free-tier cloud GPU platform was used to develop and train the models. The only project cost was approximately USD 1--2 for hosted-LLM API usage, used for benchmark setup and synthetic data generation.

\subsection{Comparative Analysis: Spider Benchmark vs. the Target ERP Schema}
\label{sec:spider}

The Spider dataset is the most widely used cross-domain Text-to-SQL benchmark. Table~\ref{tab:spider} contrasts it against the ERP application schema used in this project, to make explicit why this task is materially harder than the benchmark setting most published results are measured against.

\begin{longtable}{>{\raggedright\arraybackslash}p{0.14\linewidth} >{\raggedright\arraybackslash}p{0.4\linewidth} >{\raggedright\arraybackslash}p{0.4\linewidth}}
\caption{Spider benchmark vs. the ERP application schema used in this project.}\label{tab:spider} \\
\toprule
\textbf{Dimension} & \textbf{Spider} & \textbf{This Project's ERP Application Schema} \\
\midrule
\endfirsthead
\toprule
\textbf{Dimension} & \textbf{Spider} & \textbf{This Project's ERP Application Schema} \\
\midrule
\endhead
\endfoot
\bottomrule
\endlastfoot
Scope & 200 separate, independent databases across 138 unrelated domains (restaurants, concerts, pets, college, ...) -- tests generalization across many small, different schemas & 1 single, deeply interconnected schema across 2 related functional modules -- tests depth within one real domain \\
\addlinespace[2pt]
Schema size & About half of the 200 databases have <=5 tables; even the largest 5 databases only have 16-25 tables & 68 tables in one schema -- larger than Spider's biggest individual database \\
\addlinespace[2pt]
Columns & \textasciitilde{}27.6 columns per database on average (across \textasciitilde{}5 tables -> roughly 5-6 columns/table) & 1,078 columns, \textasciitilde{}15.9 columns per table -- about 3x denser per table than Spider's average \\
\addlinespace[2pt]
Foreign keys & \textasciitilde{}8.8 foreign keys per database on average & 69 approved foreign keys within one schema -- roughly 8x Spider's average, concentrated in a single interconnected structure rather than spread across 200 unrelated databases \\
\addlinespace[2pt]
Column naming & Natural, human-readable names (singer\_name, concert\_date) -- largely self-explanatory without domain training & Real enterprise abbreviations (e.g. \texttt{RES\_CAT}, \texttt{REV\_SEQ}, \texttt{ORDER\_ID}, \texttt{DEL\_FLG}) -- unreadable without a curated business-vocabulary layer \\
\addlinespace[2pt]
Structural traps & Generally clean, normalized schemas without large-scale key-sharing ambiguity & \textasciitilde{}40 tables share an identical composite primary key (\texttt{ORDER\_ID}, \texttt{REV\_SEQ}) -- a sibling-table trap that naive FK inference gets wrong by default \\
\addlinespace[2pt]
Silent business rules & None of this kind -- SQL correctness is derivable from the schema and question alone & Several rules not inferable from the schema at all: a default revision-sequence filter (\texttt{REV\_SEQ = 0}) must be enforced on every query regardless of retrieval; a soft-delete flag suppresses most rows on nearly every table; a status flag's ``active'' value is counter-intuitive; one party-type column silently encodes 8 different business roles \\
\addlinespace[2pt]
\end{longtable}

\subsection{Privacy, Local Deployment, and Evaluation}
\label{sec:privacy}

A secondary design goal of this project was that evaluating and deploying the SLM should require zero exposure of proprietary ERP schema or data to any external service. This was achieved as follows:

\begin{itemize}[leftmargin=1.4em, itemsep=4pt, topsep=4pt]
\item \textbf{Confidential by design} -- the ERP schema and data never leave the deploying organization's own environment during SLM inference.
\item \textbf{Local deployment} -- the trained SLM runs on-premise; no external API calls occur at inference time once the checkpoint is deployed.
\item \textbf{Comparable accuracy} -- the locally-run SLM matches the hosted frontier-LLM baseline on the held-out evaluation set (Table~\ref{tab:finalcompare}).
\item \textbf{Reproducible evaluation} -- the same pipeline and the same held-out test questions were used for both engines; only the model generating the structured intent was swapped (hosted LLM $\to$ local SLM), with a fixed checkpoint and fixed dataset split to ensure the comparison is fully reproducible internally.
\end{itemize}

No proprietary table names, column names, or business data were sent to any external LLM during evaluation of the trained SLM; results are reported here only as aggregate metrics, with no raw schema or data exposed. All schema and example identifiers in this paper have additionally been generalized for publication, as noted in Section~\ref{sec:intro}.

\subsection{Discussion and Key Findings}
\label{sec:discussion}

\begin{itemize}[leftmargin=1.4em, itemsep=4pt, topsep=4pt]
\item \textbf{Parity with the hosted LLM on the metrics that matter most}: the self-trained 3B SLM performs on par with the hosted baseline on this specific task of picking the right database tables and following business rules -- both got the right tables 92\% of the time and enforced the revision-sequence rule 98\% of the time.
\item \textbf{Reproducibility}: this was not a one-off result. The model was trained in two separate RLVR runs (Run 2 and Run 3) and produced the same accuracy both times, which increases confidence in the finding.
\item \textbf{RLVR delivered the intended improvement}: reinforcement learning took the model from a weak starting point (peak reward \textasciitilde{}1.27 after SFT) to a much stronger one (reward above 2.2), which is the improvement that closed the gap to the hosted baseline's accuracy.
\item \textbf{Training reward and real-world accuracy can diverge}: although the training reward kept improving between Run 2 and Run 3, actual accuracy (correct tables, correct rules) stayed flat. This suggests that beyond a certain point the model had already learned what it needed to for this task, and further reward-seeking was not finding new mistakes worth fixing.
\item \textbf{Training also became harder to sustain the second time} (collapsing at step 25 in Run 3 vs. step 75 in Run 2), but this did not hurt accuracy -- it indicates there was less headroom left to improve via this specific training approach, not that the model regressed.
\item \textbf{Cost efficiency}: the entire training pipeline (SFT + two RLVR runs) ran on free-tier cloud GPU credits; the only real monetary cost across the project so far was \textasciitilde{}USD 1--2 of hosted-LLM API usage for benchmark setup and synthetic data generation.
\end{itemize}

\section{Summary and Conclusions}
\label{sec:summary}

This paper designed, implemented, and evaluated a four-phase Text-to-SQL pipeline for a real enterprise ERP application spanning 68 tables and 1,078 columns across two main modules. Phases 1 through 3 -- ingestion, hybrid retrieval, and runtime inference -- are complete, tested, and operate end-to-end against the real schema, producing correct, parameterized SQL while enforcing domain-specific rules (such as a default revision-sequence filter) that are not derivable from the schema alone. Phase 4 produced a trained, locally-run 3B-parameter small language model (SFT via LoRA followed by RLVR/GRPO) that matches the accuracy of a paid, hosted frontier LLM on the core correctness metrics -- table selection (92\%) and business-rule compliance (revision-filter enforcement, 98\%) -- across two independent training runs, at a fraction of the cost and without exposing proprietary schema or data to any external service.

This demonstrates the central hypothesis of the project: that a small, self-trained model can replace an expensive general-purpose LLM for a well-scoped enterprise Text-to-SQL task without losing accuracy on the aspects that matter most for production use, while also satisfying enterprise data-governance requirements that a hosted-API-only approach cannot.

\subsection{Recommendations for Future Work}
\label{sec:future}

\begin{itemize}[leftmargin=1.4em, itemsep=4pt, topsep=4pt]
\item Integrate the trained SLM checkpoint into the runtime pipeline as a live, switchable alternative to the hosted-LLM call, with a fallback path for low-confidence predictions.
\item Close the remaining four table-selection gaps identified during RLVR Run 2 evaluation (category-table vs. filtered-anchor-table confusion, cross-module 3-table aggregations, dropped joins to party/milestone tables) via the 11 targeted golden pairs and synthetic examples prepared for Run 3, continuing with a controlled, lower-temperature RLVR schedule to avoid the early collapse observed in Run 3.
\item Backfill soft-delete filter conditions into all vocabulary entries, closing the data-quality gap identified during Phase 1/4 review.
\item Extend schema coverage to additional master-data tables (e.g. location, party/customer master, and code-definition tables) that are referenced by the existing schema but not yet ingested.
\item Incorporate a larger set of hand-labelled (question, SQL) pairs, once available, to strengthen the golden-pair-driven reward tiers (4 and 5) during RLVR.
\item Investigate alternative strategies to delay or avoid GRPO entropy collapse (e.g. KL-penalty tuning, lower sampling temperature schedules, or periodic re-sampling of training examples) so that longer, more productive RLVR runs become possible.
\end{itemize}

\subsection{Limitations}
\label{sec:limitations}

\begin{itemize}[leftmargin=1.4em, itemsep=4pt, topsep=4pt]
\item Evaluation was performed on a 50-question held-out set drawn from the same two modules used for training; broader generalization to entirely new ERP modules has not yet been tested.
\item RLVR training exhibited entropy collapse in both Run 2 (step 75) and Run 3 (step 25), limiting the total number of productive training steps achievable with the current reward design and sampling configuration.
\item The reward function's strongest tiers (4 and 5) depend on hand-verified golden (question, SQL, result) pairs, of which only 60 currently exist; a larger golden set would likely improve reward signal quality.
\item All GPU-based training was conducted on free-tier cloud credits with limited and intermittent availability, constraining the number and length of experiments that could be run.
\item Four specific table-selection error patterns (category-table confusion, cross-module 3-table joins, dropped joins to party/milestone tables) remain unresolved in the current best checkpoint and are documented as targeted future work above.
\end{itemize}

\section*{Acknowledgements}
I thank my thesis advisor for continuous guidance, valuable feedback, and encouragement throughout the course of this project, and a second reviewer for helpful comments that improved its quality. I am grateful for free-tier cloud GPU resources that made the SFT and RLVR training experiments in this project possible without incurring significant computational cost.

\begin{sloppypar}
\begin{enumerate}[leftmargin=1.6em, itemsep=4pt, topsep=4pt]
\item Yu, T. et al. (2018) `Spider: A Large-Scale Human-Labeled Dataset for Complex and Cross-Domain Semantic Parsing and Text-to-SQL Task', in \textit{Proceedings of the 2018 Conference on Empirical Methods in Natural Language Processing (EMNLP)}. Brussels, Belgium, 31 October--4 November 2018. Association for Computational Linguistics, pp. 3911--3921.
\item Zhong, V., Xiong, C. and Socher, R. (2017) `Seq2SQL: Generating Structured Queries from Natural Language using Reinforcement Learning'. \textit{arXiv preprint} \url{arXiv:1709.00103}.
\item Xu, X., Liu, C. and Song, D. (2017) `SQLNet: Generating Structured Queries from Natural Language without Reinforcement Learning'. \textit{arXiv preprint} \url{arXiv:1711.04436}.
\item Wang, B. et al. (2020) `RAT-SQL: Relation-Aware Schema Encoding and Linking for Text-to-SQL Parsers', in \textit{Proceedings of the 58th Annual Meeting of the Association for Computational Linguistics (ACL)}. Online, 5--10 July 2020. Association for Computational Linguistics, pp. 7567--7578.
\item Cormack, G.V., Clarke, C.L.A. and Buettcher, S. (2009) `Reciprocal Rank Fusion Outperforms Condorcet and Individual Rank Learning Methods', in \textit{Proceedings of the 32nd International ACM SIGIR Conference on Research and Development in Information Retrieval}. Boston, MA, USA, 19--23 July 2009. ACM, pp. 758--759.
\item Hu, E.J. et al. (2021) `LoRA: Low-Rank Adaptation of Large Language Models'. \textit{arXiv preprint} \url{arXiv:2106.09685}.
\item Shao, Z. et al. (2024) `DeepSeekMath: Pushing the Limits of Mathematical Reasoning in Open Language Models' (introduces Group Relative Policy Optimization, GRPO). \textit{arXiv preprint} \url{arXiv:2402.03300}.
\item BAAI (2024) `BGE-M3: Multi-Lingual, Multi-Functionality, Multi-Granularity Text Embeddings Through Self-Knowledge Distillation'. Beijing Academy of Artificial Intelligence. Available at: \url{https://github.com/FlagOpen/FlagEmbedding}.
\item Qwen Team, Alibaba Cloud (2024) `Qwen2.5 Technical Report'. \textit{arXiv preprint} \url{arXiv:2412.15115}.
\end{enumerate}
\end{sloppypar}

\appendix
\section{Why $k = 60$ in Reciprocal Rank Fusion}
\label{app:rrf}

$k = 60$ is a constant from the original RRF research (Cormack, Clarke \& Buettcher, 2009), and is now used almost universally as the default in RRF implementations, including this project's. It acts as a smoothing/damping constant that controls how much a single ranker's exact ordering is allowed to dominate the fused score.

\begin{longtable}{>{\raggedright\arraybackslash}p{0.16\linewidth} >{\raggedright\arraybackslash}p{0.32\linewidth} >{\raggedright\arraybackslash}p{0.4\linewidth}}
\caption{Effect of the RRF smoothing constant $k$ on rank contribution.}\label{tab:rrfk} \\
\toprule
\textbf{Rank} & \textbf{Contribution, k = 60} & \textbf{Contribution, k = 1 (much smaller)} \\
\midrule
\endfirsthead
\toprule
\textbf{Rank} & \textbf{Contribution, k = 60} & \textbf{Contribution, k = 1 (much smaller)} \\
\midrule
\endhead
\endfoot
\bottomrule
\endlastfoot
0 (top) & 1/61 = 0.0164 & 1/2 = 0.500 \\
\addlinespace[2pt]
1 & 1/62 = 0.0161 & 1/3 = 0.333 \\
\addlinespace[2pt]
4 & 1/65 = 0.0154 & 1/6 = 0.167 \\
\addlinespace[2pt]
\end{longtable}

With a small $k$, being ranked \#1 vs. \#2 makes a huge difference -- the fusion basically just trusts whichever single ranker put something first. With a large $k = 60$, the gap between rank 0 and rank 4 is tiny (0.0164 vs. 0.0154), so no single ranker's exact ordering dominates. What matters instead is whether an entry shows up consistently across multiple ranked lists, even if it is never anyone's clear \#1 -- exactly the behaviour seen in the Phase 2 worked example (Section~\ref{sec:phase2results}), where \texttt{om\_009} won not because it was \#1 anywhere in particular, but because it ranked well in both BM25 and dense search at once. $k = 60$ was empirically found, across many retrieval benchmarks, to be the value where that balance works well -- high enough to resist any one ranker's noise, not so high that ranking stops mattering at all.

\end{document}